\documentclass[10pt,twocolumn]{article}

\usepackage{authblk}
\usepackage{amsmath,amssymb}
\usepackage{graphicx}
\usepackage{geometry}
\usepackage{xcolor}
\usepackage{microtype}
\usepackage{balance}

\begin{document}

\title{Non-universality of an entropy--area matching prescription
for the Immirzi parameter}

\author[1]{Jorge Ananias Neto
\thanks{jorge.ananias@ufjf.br.}}

\affil[1]{Departamento de F\'isica,
Universidade Federal de Juiz de Fora,
Juiz de Fora, MG 36036-900, Brazil}

\date{}

\maketitle

\begin{abstract}
We investigate a phenomenological entropy--area matching prescription
inspired by the ER=EPR conjecture. For a maximally entangled
electron--positron pair, the entanglement entropy is $S=\ln 2$. 
Matching this entropy with the geometric
entropy associated with the minimal spin $j=1/2$ recovers the value
$\gamma=\ln 2/(\pi\sqrt{3})$ of the Barbero--Immirzi parameter.
Extending the prescription to multiple independent finite-dimensional
sectors yields an effective Immirzi-type coefficient that depends on
the chosen spin content. For equal-spin configurations, the coefficient
is independent of the number of sectors and is maximal at $j=1/2$.
For $j=1$, it reproduces Dreyer's value,
$\gamma=\ln 3/(2\pi\sqrt{2})$, obtained from the asymptotic quasinormal
modes of a Schwarzschild black hole. In contrast, for the sequence
$j_i=i/2$, the coefficient behaves asymptotically as
$\gamma_N\simeq 2\ln N/(\pi N)$. The entropy--area matching condition
alone therefore does not determine a universal coefficient. For this
sequence, the associated effective areas remain discrete, although
their relative spacing tends to zero for large $N$.
\end{abstract}

\section{Introduction}

Understanding how gravity and quantum mechanics might be reconciled has
motivated the study of possible connections between spacetime geometry and
quantum entanglement. One proposal in this direction is the ER=EPR
conjecture, according to which entangled systems may be connected through
non-traversable Einstein--Rosen (ER) bridges~\cite{ms,mvr,gp,mss,ft1,ft2,
log,jlss}. This viewpoint suggests that entanglement~\cite{epr1} may play a
role in the emergence of spacetime geometry. However, the conjecture still
lacks direct empirical support, and its precise physical implementation
remains unclear. Several studies have explored possible realizations of this
connection, including gravitational analogs, quantum correlation bounds, and
thermodynamic interpretations of entanglement  (see Ref.~\cite{dmsf} 
and references therein).

In Loop Quantum Gravity (LQG), spacetime geometry is described in terms of
spin networks, and geometric operators have discrete spectra
\cite{lqg,lqg2,lqg3,lqg4,btt}. The edges of a spin network are labeled by
quantum numbers corresponding to irreducible $\mathrm{SU}(2)$
representations. These labels, denoted by $j$, take half-integer or integer
values, $  j=\frac{1}{2},1,\frac{3}{2},\dots\,$.
When a spin-network edge intersects a surface, its contribution to the area
is
\begin{equation}
\label{area}
a(j)
=
8\pi\gamma\ell_P^2\sqrt{j(j+1)} \,,
\end{equation}
where $\gamma$ is the Barbero--Immirzi parameter~\cite{immi,barb} and
$\ell_P$ is the Planck length. The minimal nonzero area contribution is
obtained for $j=1/2$.

An important treatment of microscopic black-hole state counting, including
contributions from black-hole quasinormal modes, was developed by
Dreyer~\cite{dre} and subsequently extended in Ref.~\cite{eu3}. These
approaches lead to specific values of the Immirzi parameter once the
Bekenstein--Hawking entropy is reproduced. The present analysis does not
rely on microscopic counting of black-hole horizon states. Instead, the
effective Immirzi-type coefficient considered here emerges from a
phenomenological correspondence between entanglement entropy and geometric
entropy motivated by ER=EPR. We also note that the Immirzi parameter was
previously obtained without microscopic state counting by using the
Landauer principle~\cite{eu1}.

In a related approach, Ref.~\cite{ftamb} associated the ER=EPR correspondence
with the minimal area of a wormhole throat and obtained a value of the
Immirzi parameter consistent with LQG. The entanglement entropy corresponding
to this area was taken to be
$S_{\mathrm{EPR}}=\ln 2$. The physical meaning of this single bit, however,
remained unclear.

In this paper, we identify this bit with the entanglement of a maximally
entangled electron--positron pair. Since both particles have spin $1/2$,
the reduced spin Hilbert space has dimension two, giving
$S_{\mathrm{EPR}}=\ln 2$. We then extend the same entropy--area matching
prescription to systems with several independent finite-dimensional sectors.
The resulting effective Immirzi-type coefficient depends on the labels
assigned to these sectors and is therefore not universal. Throughout this
work, we adopt natural units and set $k_B=1$.

\section{Effective Immirzi-type coefficient from ER=EPR}

For a maximally entangled pair of spin-$j$ particles, the reduced density
matrix of either particle has dimension $2j+1$. The corresponding
entanglement entropy is therefore
\begin{equation}
\label{ent1}
S_{\mathrm{EPR}}(j)
=
\ln(2j+1) \,.
\end{equation}
For $j=1/2$, Eq.~(\ref{ent1}) gives
$S_{\mathrm{EPR}}=\ln 2$, which is the entanglement entropy of a maximally
entangled electron--positron spin pair~\cite{vedral,chuang}.

We now assume that the total Hilbert space has a tensor-product structure
formed by $N$ independent finite-dimensional sectors and that each sector
is maximally entangled. The integer $N$ therefore denotes the number of
independent EPR sectors, which are matched phenomenologically to $N$
effective punctures on the ER side. Under this assumption, the total
entanglement entropy is
\begin{equation}
\label{eprn}
S_{\mathrm{EPR}}
=
\sum_{i=1}^{N}\ln(2j_i+1) \,,
\end{equation}
where each $j_i$ is used as an effective label for a sector with
$ d_i=2j_i+1 $ accessible states.

When a sector carries an actual $\mathrm{SU}(2)$ representation, $j_i$ may
be interpreted as a physical angular-momentum quantum number. For a generic
finite-dimensional sector, however, $j_i$ only parametrizes the dimension
of the corresponding Hilbert subspace and should not necessarily be
interpreted as a physical spin. The additivity in Eq.~(\ref{eprn}) follows
from the assumed independence of the sectors.

On the geometric side, the total area associated with $N$ punctures is
\begin{equation}
\label{atot}
A_{\mathrm{ER}}
=
8\pi\gamma_N\ell_P^2
\sum_{i=1}^{N}\sqrt{j_i(j_i+1)} \,.
\end{equation}
The associated geometric entropy is then
\begin{equation}
\label{ern}
S_{\mathrm{ER}}
=
\frac{A_{\mathrm{ER}}}{4\ell_P^2}
=
2\pi\gamma_N
\sum_{i=1}^{N}\sqrt{j_i(j_i+1)} \,.
\end{equation}

Motivated by the ER=EPR conjecture, we now implement the central
assumption of the present construction. In this effective description,
the entanglement entropy of the EPR system is identified with the
geometric entropy associated with the ER throat,
\begin{equation}
\label{eprer}
S_{\mathrm{EPR}}=S_{\mathrm{ER}} \,.
\end{equation}
Using Eqs.~(\ref{eprn}) and~(\ref{ern}), this condition becomes
\begin{equation}
\label{matching}
\sum_{i=1}^{N}\ln(2j_i+1)
=
2\pi\gamma_N
\sum_{i=1}^{N}\sqrt{j_i(j_i+1)} \,.
\end{equation}

In our model, we assume a one-to-one correspondence
between $N$ independent internal EPR sectors
characterized by $j_i^{(\mathrm{EPR})}$ and $N$ LQG
punctures carrying spin labels $j_i^{(\mathrm{ER})}$.
All these punctures lie on the same surface,
which we identify with a single ER throat.
This correspondence and the identification of the
common surface with an ER throat constitute a purely
phenomenological construction.
It is not derived from the ER=EPR conjecture.
Here, $N$ refers to different internal degrees of freedom
of a single entangled pair.

In Eq.~(\ref{matching}), we explicitly identify
$j_i^{(\mathrm{EPR})}\equiv j_i^{(\mathrm{ER})}$.
For each EPR sector, the Hilbert space of each member
of the pair has dimension $2j_i^{(\mathrm{EPR})}+1$,
while the $\mathrm{SU}(2)$ representation carried by
the corresponding LQG puncture has dimension
$2j_i^{(\mathrm{ER})}+1$.
The ansatz therefore equates these two dimensions.
This identification simplifies the calculations by
allowing the entropy--area matching condition to be
expressed in terms of a single set of spin labels $j_i$,
leading to Eq.~(\ref{gn}).

The physical content of this ansatz is to use the same
spin label to determine the entanglement entropy of each
maximally entangled EPR sector and the geometric entropy
contribution associated with the area of the corresponding
LQG puncture through the Bekenstein--Hawking relation.
This correspondence does not imply an identification of
the microscopic degrees of freedom of the matter and
geometric sides.

The results obtained depend on this ansatz, and different
assignments of spin labels to the punctures would generally
lead to different effective coefficients. The present
construction also assumes independent, maximally entangled
sectors. For a sector that is not maximally entangled,
the entropy is smaller than $\ln(2j_i+1)$, and the entropy
can no longer be inferred from the sector dimension alone.

The effective Immirzi-type coefficient implied by the matching condition,
Eq.~(\ref{matching}), is
\begin{equation}
\label{gn}
\gamma_N
=
\frac{\displaystyle\sum_{i=1}^{N}\ln(2j_i+1)}
{\displaystyle
2\pi\sum_{i=1}^{N}\sqrt{j_i(j_i+1)}} \,,
\end{equation}
where each $j_i$ takes values in
$\frac{1}{2},1,\frac{3}{2},2,\dots$.

A direct ER=EPR motivation for Eq.~(\ref{eprer}) is provided by Dai
et al.~\cite{dmsf}. In the black-hole realization of ER=EPR, they identify
the entanglement entropy of two maximally entangled black holes with the
Bekenstein--Hawking entropy of either black hole. They further associate
this entropy with the area of the minimal cross section of the corresponding
Einstein--Rosen bridge.

Independently, Donnelly~\cite{donnelly} studied the entanglement entropy of
a spin-network state across the boundary of an arbitrary spatial region. He
showed that this entropy is given by
$S_{\mathrm{E}}=\sum_p\ln(2j_p+1)$,
which has the same form as Eq.~(\ref{eprn}). The sum runs over the punctures
at which the spin network intersects the boundary.

\section{Multiple internal degrees of freedom and the effective
Immirzi-type coefficient}

For $N=1$, the internal structure of the maximally entangled
electron--positron pair is determined solely by the spin degree of freedom.
Taking $j_1=1/2$ in Eq.~(\ref{gn}) gives
\begin{equation}
\label{g1}
\gamma_{e^-e^+}
=
\frac{\ln 2}{\pi\sqrt{3}}
\simeq
0.1274 \,.
\end{equation}
This reproduces the value obtained within specific LQG-inspired
entropy--area matching prescriptions, including those based on the ER=EPR
conjecture~\cite{ftamb} and the Landauer principle~\cite{eu1}. 

The recovery of the value $\gamma=\ln 2/(\pi\sqrt{3})$ does not constitute
the main result of the present work. Rather, it provides a consistency check
showing that the effective correspondence adopted here reproduces the result
obtained by matching the one-bit entropy, $S=\ln 2$, to the geometric entropy
associated with the minimal spin $j=1/2$.

Equation~(\ref{gn}) shows that the behavior of $\gamma_N$ depends on the
chosen spin content. If all sectors carry the same label, $j_i=j$, one
obtains
\begin{equation}
\label{gsame}
\gamma_N
=
\frac{\ln(2j+1)}
{2\pi\sqrt{j(j+1)}} \,,
\end{equation}
which is independent of $N$. For the allowed spin values
$j=1/2,1,3/2,\ldots$, the expression in Eq.~(\ref{gsame}) attains its
maximum at the minimal spin $j=1/2$. In this case,
$\gamma_N=\ln 2/(\pi\sqrt{3})$. Therefore, within the present
entropy--area matching prescription, the minimal-spin configuration
yields the largest value of the effective Immirzi-type coefficient.

For $j=1$, Eq.~(\ref{gsame}) gives
$\gamma_N=\ln 3/(2\pi\sqrt{2})$, in agreement with
Eq.~(12) of Ref.~\cite{dre} evaluated at $j_{\min}=1$.
In Dreyer's approach, the asymptotic quasinormal modes
of a Schwarzschild black hole determine the area quantum
$\Delta A=4\ell_P^2\ln 3$, which is identified with the
area contribution of a single puncture. Requiring consistency
with the Bekenstein--Hawking entropy then selects
$j_{\min}=1$ (see also Ref.~\cite{eu2}).

In our construction, the factor $\ln 3$ arises from the
entanglement entropy of a maximally entangled EPR sector
of local dimension $2j+1=3$. For the equal-spin configuration
with $j=1$, using $\gamma=\gamma_N=\ln 3/(2\pi\sqrt{2})$
in the area formula of Eq.~(1) gives
$a(1)=8\pi\gamma_N\ell_P^2\sqrt{2}=4 \ln 3 \;\ell_P^2$
per puncture. Thus, the area per puncture obtained from
entropy matching equals the area quantum inferred from
quasinormal modes in Dreyer's approach. This explains the
agreement at the algebraic level. Whether it reflects a
deeper physical connection remains open.

A different behavior follows from the illustrative sequence
\begin{equation}
\label{sequence}
j_i=\frac{i}{2} \,,
\qquad i=1,\dots,N \,,
\end{equation}
for which progressively larger sectors enter the matching condition.

For $N=2$, Eq.~(\ref{eprn}) gives
\begin{equation}
S_{\mathrm{EPR}}
=
\ln 2+\ln 3
=
\ln 6 \,,
\end{equation}
and Eq.~(\ref{gn}) yields
\begin{equation}
\gamma_2
=
\frac{\ln 6}
{\pi\!\left(\sqrt{3}+2\sqrt{2}\right)}
\simeq
0.1251 \,.
\end{equation}

\begin{figure}[ht]
\centering
\includegraphics[width=0.92\columnwidth]{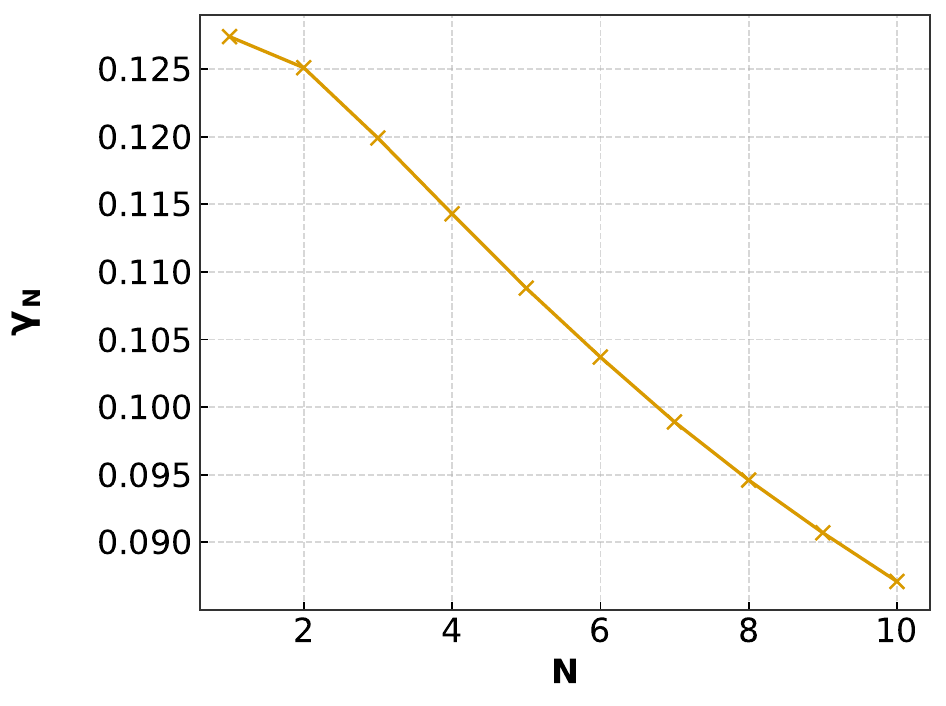}
\caption{Effective Immirzi-type coefficient $\gamma_N$ for the sequence
$j_i=i/2$, as obtained from Eq.~(\ref{gn}).}
\label{ereprfig}
\smallskip
\noindent{\footnotesize\textbf{Alt text:} Line plot of the effective
Immirzi-type coefficient $\gamma_N$ as a function of $N$ for the
sequence $j_i=i/2$, showing that $\gamma_N$ decreases monotonically
as $N$ increases from 1 to 10.}
\end{figure}

For $N=3$, the entanglement entropy becomes
\begin{equation}
S_{\mathrm{EPR}}
=
\ln 2+\ln 3+\ln 4
=
\ln 24 \,,
\end{equation}
and the corresponding effective coefficient is
\begin{equation}
\gamma_3
=
\frac{\ln 24}
{\pi\!\left(
\sqrt{3}+2\sqrt{2}+\sqrt{15}
\right)}
\simeq
0.1200 \,.
\end{equation}
Figure~\ref{ereprfig} shows that $\gamma_N$ decreases monotonically with
$N$ for the sequence $j_i=i/2$.

The contrast between Eqs.~(\ref{gsame}) and~(\ref{sequence}) shows that the
decreasing behavior of $\gamma_N$ is not a universal consequence of
increasing the number of sectors or punctures. It is a consequence of the
particular sequence of labels used in the entropy--area matching
prescription.

\section{Asymptotic analysis}

To obtain the asymptotic form of $\gamma_N$ for $j_i=i/2$ at large $N$, we relabel the sequence as
\begin{equation}
\label{jn}
j_n=\frac{n}{2} \,,
\end{equation}
where $n=1,\dots,N$.
With this redefinition, the numerator
in Eq.~(\ref{gn}) becomes
\begin{equation}
\sum_{i=1}^{N}\ln(2j_i+1)
=
\sum_{n=1}^{N}\ln(n+1)
=
\ln[(N+1)!] \,.
\end{equation}
Using Stirling's formula, we obtain
\begin{equation}
\begin{aligned}
\ln\big[(N+1)!\big]
&=(N+1)\ln(N+1)-(N+1)
\\
&\quad
+\frac{1}{2}\ln\big[2\pi(N+1)\big]
+\frac{1}{12(N+1)}
\\
&\quad
+O\big((N+1)^{-3}\big) \,.
\end{aligned}
\end{equation}
Thus, the dominant term in the numerator of Eq.~(\ref{gn}) is
\begin{equation}
\label{num}
\sum_{i=1}^{N}\ln(2j_i+1)
\simeq
N\ln N \,.
\end{equation}

For the denominator of Eq.~(\ref{gn}), we note that
\begin{equation}
\label{den}
2\pi\sum_{i=1}^{N}\sqrt{j_i(j_i+1)}
=
\pi\sum_{n=1}^{N}\sqrt{n(n+2)} \,,
\end{equation}
where we have again used $j_i=n/2$. To evaluate Eq.~(\ref{den}) for
$N\gg1$, we first expand $\sqrt{n(n+2)}$ for $n\gg1$, obtaining
\begin{equation}
\label{bsq}
\sqrt{n(n+2)}
=
n+1-\frac{1}{2n}
+\frac{1}{2n^2}
+\mathcal{O}(n^{-3}) \,.
\end{equation}
Therefore, Eq.~(\ref{den}) may be written as
\begin{equation}
\begin{aligned}
\pi\sum_{n=1}^{N}\sqrt{n(n+2)}
&=
\pi\left(
\sum_{n=1}^{N}n
+\sum_{n=1}^{N}1
\right.
\\
&\qquad\left.
-\frac{1}{2}\sum_{n=1}^{N}\frac{1}{n}
+\frac{1}{2}\sum_{n=1}^{N}\frac{1}{n^2}
\right)
+O(1) \,.
\end{aligned}
\end{equation}

Using the standard summations
\begin{align}
\label{somas}
\sum_{n=1}^{N}n
&=
\frac{N(N+1)}{2} \,,
\\[3pt]
\sum_{n=1}^{N}1
&=
N \,,
\\[3pt]
\label{e18}
\sum_{n=1}^{N}\frac{1}{n}
&=
\ln N+\gamma_{\!E}
+\frac{1}{2N}
+\mathcal{O}(N^{-2}) \,,
\\[3pt]
\label{e19}
\sum_{n=1}^{N}\frac{1}{n^2}
&=
\frac{\pi^2}{6}
-\frac{1}{N}
+\mathcal{O}(N^{-2}) \,,
\end{align}
where $\gamma_{\!E}=0.57721$ is the Euler--Mascheroni constant, we find that
the denominator of Eq.~(\ref{gn}) behaves asymptotically as
\begin{equation}
\label{fden}
\begin{aligned}
\pi\sum_{n=1}^{N}\sqrt{n(n+2)}
&=
\frac{\pi}{2}N^2
+\frac{3\pi}{2}N
-\frac{\pi}{2}\ln N
\\
&\quad
+C+\mathcal{O}(N^{-1}) \,,
\end{aligned}
\end{equation}
where $C$ is a finite constant. The omitted terms contribute only to the
value of $C$ and do not affect the leading asymptotic behavior.
Thus, the leading contribution in Eq.~(\ref{fden}) is
\begin{equation}
\label{fden2}
\pi\sum_{n=1}^{N}\sqrt{n(n+2)}
\simeq
\frac{\pi N^2}{2} \,,
\end{equation}
or, equivalently,
\begin{equation}
\label{fden3}
2\pi\sum_{i=1}^{N}\sqrt{j_i(j_i+1)}
\simeq
\frac{\pi N^2}{2} \,.
\end{equation}
Substituting Eqs.~(\ref{num}) and~(\ref{fden3}) into Eq.~(\ref{gn}), we
obtain
\begin{equation}
\label{gni}
\gamma_N
\simeq
\frac{2\ln N}{\pi N}
\longrightarrow 0 \,,
\qquad
N\to\infty \,.
\end{equation}
For the sequence $j_i=i/2$, the effective coefficient becomes progressively
smaller as the number of accessible sectors increases. This behavior agrees
with the result shown in Fig.~\ref{ereprfig}.

The effective area associated with the ER throat is
\begin{equation}
\label{aer}
A_{\mathrm{ER}}(N)
=
8\pi\ell_P^2\gamma_N
\sum_{i=1}^{N}\sqrt{j_i(j_i+1)} \,.
\end{equation}
Using Eq.~(\ref{gn}), this expression reduces exactly to
\begin{equation}
\label{aer2}
A_{\mathrm{ER}}(N)
=
4\ell_P^2
\sum_{i=1}^{N}\ln(2j_i+1) \,.
\end{equation}

The quantity $A_{\mathrm{ER}}(N)$ defined in
Eq.~(\ref{aer2}) represents an effective throat area
associated with the independent internal degrees
of freedom of a single entangled electron--positron
pair. By the adopted matching condition, the geometric
entropy associated with this area through the
Bekenstein--Hawking relation equals the total
entanglement entropy of the EPR sectors.
This interpretation is motivated by the entropy--area
relation for the minimal cross section of an
Einstein--Rosen bridge discussed in
Ref.~\cite{dmsf}.

The construction uses the form of the LQG area spectrum,
with an effective coefficient $\gamma_N$ fixed by the
entropy matching. This coefficient can vary from one
configuration to another. For this reason, the values
$A_{\mathrm{ER}}(N)$ should not, in general, be interpreted
as eigenvalues of a single LQG area operator with
fixed $\gamma$.

In LQG, an area operator can be associated with a
chosen two-dimensional surface, without requiring
a classical background metric.
The area operator alone does not identify a given
surface as an ER throat. In our model, the $N$ punctures
on a common surface correspond to the $N$ independent
internal EPR sectors of a single entangled pair.
The interpretation of this surface as a single effective
ER throat is a phenomenological assumption.
A correspondence between $A_{\mathrm{ER}}(N)$ and
the throat area of a classical Einstein--Rosen bridge
is not established here.

For the sequence $j_i=j$, Eq.~(\ref{aer2}) gives
\begin{equation}
\label{apaj}
A_{\mathrm{ER}}(N)
=
4\ell_P^2 N \ln(2j+1) \,.
\end{equation}

The increment between two consecutive effective configurations is
\begin{equation}
\begin{aligned}
\Delta A_{\mathrm{ER}}(N)
&\equiv
A_{\mathrm{ER}}(N+1)-A_{\mathrm{ER}}(N) \\
&=
4\ell_P^2 \ln(2j+1) \,.
\end{aligned}
\end{equation}
Comparing this increment with the total effective area in
Eq.~(\ref{apaj}), one finds
\begin{equation}
\label{dajfj}
\frac{\Delta A_{\mathrm{ER}}}
     {A_{\mathrm{ER}}}
=
\frac{1}{N}
\longrightarrow 0 \,.
\end{equation}
Equation~(\ref{dajfj}) shows that, for the sequence $j_i=j$, even though
the sequence of effective area values in Eq.~(\ref{apaj}) remains discrete,
the separation between neighboring values becomes progressively smaller
relative to the total area as $N$ increases. Hence, in the macroscopic
regime, the discrete spacing between neighboring area values becomes
negligible compared with the total area.

For the sequence $j_i=i/2$, Eq.~(\ref{aer2}) gives
\begin{equation}
A_{\mathrm{ER}}(N)
=
4\ell_P^2 \ln[(N+1)!] \,.
\end{equation}
Its large-$N$ behavior is
\begin{equation}
\label{apa}
A_{\mathrm{ER}}(N)
\simeq
4\ell_P^2 N\ln N \,.
\end{equation}

The increment between two consecutive effective configurations is
\begin{equation}
\Delta A_{\mathrm{ER}}(N)
\equiv
A_{\mathrm{ER}}(N+1)-A_{\mathrm{ER}}(N) \,.
\end{equation}
For the sequence $j_i=i/2$, this increment is given exactly by
\begin{equation}
\Delta A_{\mathrm{ER}}(N)
=
4\ell_P^2 \ln(N+2) \,,
\end{equation}
and, for large $N$,
\begin{equation}
\Delta A_{\mathrm{ER}}(N)
\simeq
4\ell_P^2 \ln N \,.
\end{equation}
Comparing this increment with the total effective area in
Eq.~(\ref{apa}), one obtains
\begin{equation}
\label{dajf}
\frac{\Delta A_{\mathrm{ER}}}
     {A_{\mathrm{ER}}}
\simeq
\frac{1}{N}
\longrightarrow 0 \,.
\end{equation}
As in the equal-spin case, for the sequence $j_i=i/2$, the effective area
remains discrete, while the relative separation between neighboring values
tends to zero as $N$ increases. The discrete structure therefore persists
in the macroscopic limit, but the spacing between adjacent levels becomes
negligible relative to the total area.

\section{Conclusions}

In this work, we investigated a phenomenological entropy--area matching
prescription inspired by the ER=EPR correspondence. Starting from a
maximally entangled electron--positron pair, matching the one-bit
entanglement entropy, $S=\ln 2$, with the geometric entropy associated
with the minimal spin $j=1/2$ reproduces the usual value
$\gamma=\ln 2/(\pi\sqrt{3})$. In the present construction, this result
provides a consistency check rather than the main conclusion.

The extension to multiple independent sectors leads to an effective
Immirzi-type coefficient that depends explicitly on the labels assigned
to the accessible sectors. For equal-spin configurations, $\gamma_N$ is
independent of $N$ and attains its maximum over the allowed spins at
$j=1/2$, yielding $\gamma_N=\ln 2/(\pi\sqrt{3})$. For $j=1$, the same
expression also reproduces Dreyer's quasinormal-mode value, although the
underlying physical motivation is different. In contrast, for the
sequence $j_i=i/2$, the coefficient decreases as shown in
Eq.~(\ref{gni}). This comparison shows that the effective coefficient is
not fixed by the entropy--area matching condition alone and is therefore
not universal.

For the sequence $j_i=i/2$, the relative increment between consecutive
effective entropy-matched areas behaves as $1/N$ and becomes negligible
as $N$ increases. The effective areas nevertheless remain discrete. This
behavior follows from the phenomenological matching condition and from
the chosen sequence of accessible sectors.

The non-universality established here concerns the
effective entropy--area matching coefficient $\gamma_N$,
rather than the fundamental Immirzi parameter of LQG.
As discussed above, this coefficient depends on the adopted
matching prescription, including the ansatz
$j_i^{(\mathrm{EPR})}=j_i^{(\mathrm{ER})}$,
and on the choices of spin labels for the LQG punctures
considered in this work, namely $j_i=j$ for all punctures or
$j_i=i/2$. Therefore, our result does not imply a loss of
predictive power of LQG. Selecting a preferred value within
this phenomenological construction would require additional
physical input, such as a microscopic state-counting
prescription or a dynamical principle restricting the
admissible choices of these labels. The present model
provides no independent observational criterion for this
selection.

\section*{Funding}

This work was partially supported by CNPq (Conselho Nacional de Desenvolvimento Científico e 
Tecnológico, Brazil) under Grant No.~305984/2023-3.

\section*{Conflicts of interest}

None declared.

\section*{Data availability}

No new data were generated or analyzed in support of this research.

\end{document}